\documentclass[12pt]{iopart}

\usepackage{graphicx}
\usepackage{dcolumn}
\usepackage{bm}
\usepackage{hyperref}

\usepackage{multirow}%
\usepackage{amsmath,amssymb,amsfonts}%
\usepackage{tabularx,booktabs}
\usepackage{mathtools}
\usepackage{gensymb}

\begin{document}

\title[Four-dimensional Einstein Metrics from Pairs of Dilaton Theories]{Four-dimensional Einstein Metrics from Pairs of Dilaton Theories}

\author{Jack C. M. Hughes$^{1,2}$ \& Fedor V. Kusmartsev$^{2}$}

\address{
  \small $^{1}$Department of Public Health and Epidemiology, College of Medicine and Health Sciences, Khalifa University, PO Box 127788, Abu Dhabi, United Arab Emirates\\
  \small $^{2}$Department of Physics, College of Engineering and Physical Sciences, Khalifa University, PO Box 127788, Abu Dhabi, United Arab Emirates}
\ead{jack.hughes@ku.ac.ae}
\vspace{10pt}
\begin{indented}
\item[]December 2026 
\end{indented}

\begin{abstract}
    We consider $2 + 2$ conformal products from the perspective of dilaton gravity. The Einstein constraint on the bulk enforces the conformal factor to decouple into functions on both the base and the fiber separately. Then, the equations for their respective Gaussian curvatures are exactly those that result from a dilaton theory on each component. Depending on how the two curvatures are related, the theories effectively `combine' to determine various aspects of the bulk, including isometries and the cosmological constant $\Lambda$ through the sum of their respective Casimirs. When the dilatons are allowed to vary, the bulk is guaranteed to be Petrov type-D which allows us to construct its conformal K\"ahler structure and associated Killing vectors (which are generated by the dilaton fields). A nice example is the C-metric, where from an exact pair of dilaton theories we can construct accelerating Schwarzschild de Sitter.
\end{abstract}

\section{Introduction}
In this note we will be interested in interpreting the results of \cite{moroianu_conformal_2026} (which are of a primarily mathematical nature) in the context of General Relativity. Briefly, \cite{moroianu_conformal_2026} (see also \cite{moroianu_einstein_2024, jizba_direct_2026, kuhnel_conformally_2016}) is concerned with what we can call \textit{conformal product manifolds}. The idea here is similar to that of a warped product manifold: $\mathcal{M} = F \times_f B$ is a product of a fiber geometry with a base geometry, with the metric subsequently decomposing as $g_{\mathcal{M}} = g_F \oplus f^2 g_B$ (for some smooth positive function $f$). These kinds of spaces, their relationship to gravity and the associated Einstein structures are well known \cite{hughes_warped_2026, carot_geometry_1993, kim_warped_2006, oneill_semi-riemannian_1983}. In contrast, a conformal product is a manifold whose metric is only \textit{conformal} to a product i.e., $g_{\mathcal{M}} = \Omega^{-2} (g_F \oplus g_B)$. In this case, it is both the fiber and the base that are being scaled by the same factor which is a function of the coordinates on the bulk. If in addition we demand that the bulk manifold be \textit{Einstein} \cite{besse_einstein_1987}
\begin{equation}\label{Einstein_Condition}
    \text{Ric}_{\mathcal{M}} \propto g_{\mathcal{M}}  \quad \Rightarrow \quad \text{Ric}_{\mathcal{M}} = \Lambda g_{\mathcal{M}}, \; \Lambda \in \mathbb{R}
\end{equation}
then we are in the interesting situation in which we have a manifold satisfying the vacuum Einstein field equations which is related via a conformal transformation to a product structure. The emphasis of \cite{moroianu_einstein_2024} is that this may offer some path to a partial classification of Einstein manifolds, particularly in four dimensions, which is an important open problem in differential geometry \cite{besse_einstein_1987, ho_einstein_2025, anderson_survey_2009}.

As is well known, General Relativity admits many reformulations in four dimensions \cite{krasnov_formulations_2020}. While this typically includes changing the space over which to define the fundamental fields (for instance, by working not with the bundle of symmetric 2-tensors but instead the bundle of self-dual 2-forms \cite{atiyah_self-duality_1978}), there are special approaches that allow us to find solutions to the (vacuum) Einstein field equations via data contained in higher-dimensional spaces. A very important example is Twistor theory, which allows us to encode the conformal structure of a self-dual 4-manifold into holomorphic functions on a higher-dimensional complex space, namely Twistor space \cite{penrose_nonlinear_1976, atiyah_twistor_2017}. There has been a resurgence of activity in the subject recently in the context of scattering from self-dual black holes and new approaches to the Googly Problem \cite{adamo_dual_2026, adamo_graviton_2026, adamo_scattering_2023, adamo_schwarzschild_2026, kim_incidence_2026}. In addition to this, Hitchin demonstrated that $G_2$ structures in seven dimensions provide the 3-forms with a means of generating metrics \cite{hitchin_stable_2001}. It is possible to equip these 3-forms with a topological field theory whose critical points are Einstein metrics \cite{gerasimov_towards_2005}. Krasnov was able to demonstrate that compactifying this theory over the three-sphere yields GR in Pleba\'nski's formulation \cite{krasnov_general_2017}, and (through Hitchin's formula for the metric) provides an origin for the Urbantke formula for the conformal class of a metric generated by $\mathfrak{su}(2)$ structures \cite{krasnov_lorentzian_2024, urbantke_integrability_1984}.

An alternative approach is to begin instead from lower-dimensional data and build up to four-dimensional GR. As a consequence of relationships that exist between mini-twistor spaces and Einstein-Weyl spaces, one can construct a four-dimensional anti-self-dual conformal structure from a three-dimensional Einstein-Weyl space together with a solution of a generalized monopole equation \cite{jones_minitwistor_1985}. Closely related to this is the Gibbons-Hawking construction for Ricci flat hyper-K\"ahler metrics (the self-dual black holes described above) from harmonic data on a flat three-dimensional base \cite{gibbons_gravitational_1978, araneda_hyper-kahler_2023, dunajski_solitons_2024, franchetti_monopoles_2016}. These ideas are what we could call \textit{constructive}, in the sense that one is not worried about what is happening dynamically in the lower-dimensional spaces (i.e. if some field theory is defined on them), taking them to be fixed but nevertheless wanting to satisfy the Einstein condition in four dimensions. By contrast, the fact that the eternal anti-de Sitter black hole is holographically dual to a pair of lower-dimensional conformal field theories in the thermofield-double state, matched by an entangled state on the two boundaries, appears more in the spirit of the higher-dimensional approaches in that what matters is \textit{the theory itself} in the lower dimension \cite{maldacena_eternal_2003, almheiri_models_2015}.

In the following we meet somewhere in the middle through considering $2+2$ conformal products that we restrict to be Einstein. The idea here is that the off-diagonal components of the Ricci tensor in the conformal product contain mixed derivatives of the conformal factor, which when forced to vanish decouple the contributions from the base and the fiber via $\Omega = \phi_F + \phi_B$. One can then frame the remaining Einstein conditions in terms of these functions and it follows that locally $\phi_F,\phi_B$ satisfy the field equations of a two-dimensional dilaton theory on their respective factor for the pair ($g_i, \phi_i$). One can then consider the reverse problem, namely take two dilaton theories and constrain their potentials to ensure the combination $g_4 = (\phi_F + \phi_B)^{-2}(g_F \oplus g_B)$ satisfies the vacuum field equations. It turns out that the potentials must share coefficients and be of at most quadratic degree. Each factor theory has a conserved quantity $C_i$ which through the associated Poisson structure is simply the Casimir function of its target-space Poisson bracket. The reconstructed metric has cosmological constant $\Lambda = -3(C_F + C_B)$, so preserving $\Lambda$ selects which solutions of the matched theories can be paired.

We illustrate the construction with a pair of Jackiw-Teitelboim theories and with the uncharged C-metric, and show how the dilatons generate bulk isometries and serve as Hamiltonians for the conformal K\"ahler structures in the Riemannian case.

\section{Einstein Conformal Products}
Having a metric of a bulk Einstein manifold $\mathcal{M}$ conformally related to a product structure
\begin{equation}\label{Conformal_Metric}
    g_{\mathcal{M}} = \Omega^{-2} (g_F \oplus g_B), \quad \Omega > 0
\end{equation}
is algebraically a rather strong restriction \cite{moroianu_einstein_2024}. This follows from the interaction between the decomposition of the curvature into the product factors and the conformal transformation of the Ricci tensor. For the latter, denoting $\overline{g} = g_F \oplus g_B$ (and similarly for operators), this transformation is given by \cite{besse_einstein_1987, kroon_conformal_2023}
\begin{equation}\label{Ric_Conf}
    \text{Ric}(g_{\mathcal{M}}) = \text{Ric}(\overline{g}) + 2\Omega^{-1} \overline{\nabla}^2 \Omega + \big(\Omega^{-1} \overline{\Delta} \Omega - 3 \Omega^{-2} \vert d\Omega\vert^2_{\overline{g}} \big) \overline{g}.
\end{equation}

At each point of $M_F \times M_B$ let us use the coordinates $(x_1, x_2, y_1 , y_2)$, such that the Ricci tensor of the bulk can be written as a $4\times 4$ matrix with $2\times 2$ blocks:
\begin{equation}
    \text{Ric}(g_{\mathcal{M}}) = \begin{pmatrix}
        \text{Ric}_{xx} & \text{Ric}_{xy} \\
        \text{Ric}_{yx} & \text{Ric}_{yy}
    \end{pmatrix}.
\end{equation}
Each of the blocks in the above is determined by the conformal transformation (\ref{Ric_Conf}). As a consequence of the product structure, the off-diagonal components involve only mixed derivatives of the conformal factor; explicitly
\begin{equation}\label{Ric_Matrix}
    \text{Ric}(g_{\mathcal{M}}) = \begin{pmatrix}
        \text{Ric}(g_F) + 2\Omega^{-1} (\overline{\nabla}\Omega)_{xx} + Q g_F & 2 \Omega^{-1} \partial_x \partial_y \Omega\\
        2 \Omega^{-1} \partial_y \partial_x \Omega & \text{Ric}(g_B) + 2\Omega^{-1} (\overline{\nabla}\Omega)_{yy} + Q g_B
    \end{pmatrix},
\end{equation}
where $Q = \Omega^{-1} \overline{\Delta} \Omega - 3 \Omega^{-2} \vert d\Omega\vert^2_{\;\overline{g}}$.

We now impose the condition that $\mathcal{M}$ be Einstein (\ref{Einstein_Condition}), or what is effectively the vacuum Einstein equations. Since the mixed components of the bulk metric (\ref{Conformal_Metric}) are zero, one consequence of this is demanding that the off-diagonal components of (\ref{Ric_Matrix}) vanish:
\begin{equation}
    2 \Omega^{-1} \partial_x \partial_y \Omega = 2 \Omega^{-1} \partial_y \partial_x \Omega = 0.
\end{equation}
This implies 
\begin{equation}\label{Conformal_Factor_Split}
    \Omega = \phi_F(x) + \phi_B(y).
\end{equation}
In words, the Einstein structure of $\mathcal{M}$ interacts with its conformal product structure in such a way that the conformal factor necessarily decomposes into a sum of functions restricted to the base and the fiber separately. We may now use this fact on the remaining Einstein condition on the diagonal entries of (\ref{Ric_Matrix}). 

Since both the fiber and the base are two-dimensional, they individually satisfy $\text{Ric}(g_i) = K_i g_i$ with $K_i$ the associated Gaussian curvature for $i = F, B$. On either factor then, the conformal Ricci formula (\ref{Ric_Conf}) now gives 
\begin{equation}\label{Ric_After_Split}
    \text{Ric}(g_{\mathcal{M}})\big\vert_{T\mathcal{M}_i} = (K_i + Q) g_i + \frac{2}{\Omega} \nabla_i^2 \phi_i, \quad Q = \frac{\Delta_F \phi_F + \Delta_B \phi_B}{\Omega} - \frac{3 \vert d\Omega\vert^2_{\;\overline{g}}}{\Omega^2}.
\end{equation}
$Q$ is, in particular, the same scalar on both blocks in the decomposition (\ref{Ric_Matrix}). 

The Ricci curvature is a symmetric 2-tensor, so it decomposes irreducibly into trace and trace-free components. The Einstein condition (\ref{Einstein_Condition}) says that the trace-free component vanishes. It will be useful to consider these contributions separately. For the Hessian of the conformal factor $\phi_i$, we have
\begin{equation}
    \nabla_i^2 \phi_i = (\nabla_i^2 \phi_i)^{\text{TF}} + \frac{1}{2} (\Delta_i \phi_i) g_i.
\end{equation}
Taking the trace-free part of (\ref{Ric_After_Split}) all terms proportional to the metrics $g_i$ vanish, which leaves us with the condition
\begin{equation}\label{Trace_Free_Condition}
    \nabla_i^2 \phi_i = \frac{1}{2} (\Delta_i \phi_i) g_i.
\end{equation}
That is, each Hessian component of the conformal factor (\ref{Conformal_Factor_Split}) must be a multiple of the metric on its own surface \cite{moroianu_einstein_2024}. Consequently, (\ref{Ric_After_Split}) reduces to the simple form
\begin{equation}
    \text{Ric}(g_{\mathcal{M}})\big\vert_{T\mathcal{M}_i} = \bigg(K_i + Q + \frac{\Delta_i \phi_i}{\Omega}\bigg) g_i \coloneqq A_i g_i.
\end{equation}
The trace of this can now be performed and, using the Einstein condition, the difference of the two blocks yields the condition
\begin{equation}\label{Difference}
    \Omega(K_F - K_B) + \Delta_F \phi_F - \Delta_B \phi_B = 0,
\end{equation}
while the sum gives the Ricci scalar of $\mathcal{M}$:
\begin{equation}\label{Sum}
    R[g_{\mathcal{M}}] = 2\Omega^2(A_F + A_B) = 4\Lambda.
\end{equation}

\section{Dilaton Gravity}
Gravity in two dimensions is highly restricted \cite{brown_lower_1988}: curvature has only a single degree freedom (the Gaussian curvature, $K$) and surfaces are characterized by their genus which - via the Chern-Gauss-Bonnet theorem \cite{chern_simple_1944} - ensures the Einstein-Hilbert action is topological. Nevertheless, the study of gravitational theories more generally contains many surprises in two dimensions, as can be seen for instance with the link between JT/dilaton gravity and random matrix theory \cite{saad_jt_2019, johnson_solving_2021, turiaci__2023, maxfield_path_2021, turiaci_2d_2021}, strongly coupled electron systems \cite{chowdhury_sachdev-ye-kitaev_2022} and sigma models \cite{ikeda_general_1993, ikeda_two-dimensional_1994, schaller_poisson_1994}. 

Dilaton theories involve coupling a scalar field $\phi$ (the dilaton) to the Lagrangian for GR as follows \cite{grumiller_dilaton_2002}:
\begin{equation}\label{Dilaton_Action}
    I[g, \phi] = \int_M \big(\phi R[g] + V(\phi) \big) \text{vol}_g.
\end{equation}
Varying with respect to the dilaton gives
\begin{equation}\label{Dilaton_EOM}
    K = - \frac{1}{2}V'(\phi),
\end{equation}
while variation with respect to $g$ gives, after some algebra,
\begin{equation}\label{Metric_EOM}
    \nabla^2 \phi = \frac{1}{2} V(\phi)g.
\end{equation}
The point here is that these two conditions are encoded within trace-free part of the conformal product Einstein relation (\ref{Trace_Free_Condition}). Indeed, taking the divergence of (\ref{Trace_Free_Condition}) we have the identity 
\begin{equation}
    d (\Delta_i \phi_i) = -2 K_i d\phi_i.
\end{equation}
On a patch where $d\phi_i \neq 0$, we can use $\phi_i$ as one of the local coordinates. The above then says that $\Delta_i \phi_i$ has zero derivative along the level sets of $\phi_i$. It therefore depends locally only on $\phi_i$, and we can write this dependence as
\begin{equation}\label{Curv_1}
    \Delta_i \phi_i = V_i(\phi_i), \quad \Rightarrow \quad V'_i(\phi_i) = -2K_i.
\end{equation}
Inserting this into (\ref{Trace_Free_Condition}) gives us
\begin{equation}\label{Curv_2}
     \nabla_i^2 \phi_i = \frac{1}{2} V_i(\phi_i) g_i.
\end{equation}
The idea here then is that by starting from a four-dimensional Einstein metric that is conformal to a product, we may identify the contributions of $\phi_F$ and $\phi_B$ to its conformal factor $\Omega = \phi_F + \phi_B$ as dilatons on the two product surfaces. On patches where these fields vary, the two-dimensional geometry determines the potentials through the relations $\Delta_i \phi_i = V_i(\phi_i)$ and $V'_i(\phi_i) = -2K_i$. This gives us a local dilaton-gravity description of the equations on each surface that are enforced through the Einstein equations. 

\subsection{Constructing Einstein Metrics from Dilaton Theories}
The above was a precursor in the sense that one would like instead to \textit{begin with} two dilaton theories and from them construct Einstein 4-manifolds. This is particularly attractive from the perspective of gravity since one is combining two (heavily constrained) lower-dimensional models in such a way that the four-dimensional vacuum Einstein equations will be automatically satisfied. Let us imagine then that we have two dilatons with potentials $V_F$ and $V_B$ and take a solution $(g_i, \phi_i)$ on each. On a patch where $\Omega = \phi_F + \phi_B$ is non-zero, these data define the four-dimensional metric 
\begin{equation}
    g_4 = \Omega^{-2} (g_F \oplus g_B).
\end{equation}
This form already establishes that the off-diagonal blocks of the Ricci tensors decomposition (\ref{Ric_Matrix}) vanish. For $g_4$ to be Einstein, it is necessary that the dilaton potentials to be constrained in accordance with (\ref{Difference}), which can be written as
\begin{equation}
    V_F - V_B = \frac{\Omega}{2}\big(V'_F - V_B'\big).
\end{equation}
Assuming that both dilatons vary independently, the mixed derivative of this condition gives 
\begin{equation}
    V_F''(\phi_F) = V_B''(\phi_B),
\end{equation}
such that the potentials \textit{must be at most quadratic} in the fields with the same coefficients:
\begin{equation}\label{Einstein_Condition_Potentials}
    V_F(\phi_F) = b - 2\kappa \phi_F - c \phi_F^2, \quad  V_B(\phi_B) = b + 2\kappa \phi_B - c \phi_B^2.
\end{equation}
With this established, we can return to the scalar curvature. If $g_4$ is Einstein, i.e. $\text{Ric}(g_4) = \Lambda g_4$, then from (\ref{Sum}) the dilatons must satisfy
\begin{equation}\label{Einstein_Cond_Potential}
    \Lambda = - \frac{\Omega^2}{4}\big(V'_F + V'_B\big) + \frac{3\Omega}{2} \big(V_F + V_B\big) - 3 \big(\vert d\phi_F\vert^2_{g_F} + \vert d\phi_B\vert^2_{g_B}\big).
\end{equation}
We can reconstruct the final terms using the following observation. From the metric variation of the dilaton theories, we know that the potentials satisfy $\nabla_i^2 \phi_i = \frac{1}{2} V_i(\phi_i) g_i$. If we contract this with $2\nabla_i \phi_i$, we obtain 
\begin{equation}
    d\big(\vert d\phi_i\vert^2_{g_i}\big) = V_i(\phi_i) d\phi_i.
\end{equation}
Thus, introducing the primitive normalized by $W_i(0) = 0$,
\begin{equation}\label{Primitive}
    \vert d\phi_i\vert^2_{g_i} = W_i(\phi_i) + C_i, \quad W_i(\phi_i) = \int^{\phi_i}_0 V_i(s) ds = b \phi_i - \kappa_i \phi_i^2 - \frac{c}{3} \phi_i^3.
\end{equation}
With this identification, remarkably (after some algebra), the Einstein condition (\ref{Einstein_Cond_Potential}) reduces simply to a sum of the above integration constants
\begin{equation}\label{Cosmological_Constant}
    \Lambda = -3(C_F + C_B).
\end{equation}

Let us summarize the key points here for clarity.  Beginning from two dilaton theories - which amounts to a choice of 2 surfaces and 2 corresponding scalar fields, $(g_i, \phi_i)$ - we can combine them to build a 4-manifold $g_4$ which is conformal to their product. We then implement conditions on these fields that ultimately enforce $g_4$ to satisfy the vacuum Einstein equations. As we have seen, two things are required. The first is that the potentials must both be at most quadratic and they must share the same (up to a sign in the linear term) coefficients. The second is the that the cosmological constant is fixed by the conserved data of the two factors. As outlined in the next section, these constants are exactly the Casimir of the Poisson sigma model associated to the respective dilaton theory.

\subsection{Constant Curvature and JT Gravity}
A particularly important limit of the above is the linear branch defined by $c = 0$. From the dilaton equation (\ref{Dilaton_EOM}), this implies that the Gaussian curvatures of the surfaces are equal and opposite, $K_F = -K_B = \kappa$. If, for $\kappa \neq 0$, we introduce
\begin{equation}
    \Phi_i = \phi_i - \frac{b}{2\kappa_i}
\end{equation}
then the dilaton action (\ref{Dilaton_Action}) is (up to a topological term) exactly that of JT gravity \cite{mertens_solvable_2023}:
\begin{equation}
    I_i = \int_{M_i} \Phi_i \big( R[g_i] - 2\kappa_i \big) \text{vol}_{g_i}.
\end{equation}
Since the conformal factor $\Omega = \Phi_F + \Phi_B$ retains its value, the constraint $K_F + K_B = 0$ enforces $g_4$ to be conformally flat. With the Einstein condition imposed via (\ref{Cosmological_Constant}), $g_4$ is a symmetric space.

So while one can quite generally build $2+2$ Einstein manifolds from pairs of dilaton theories, we see that (considered as a limit) pairs of JT gravities with equal and opposite Gaussian curvatures can combine to instead supply $2+2$ manifolds of constant curvature in a similar manner.

\section{K\"ahler and Poisson Structures}
The Einstein metric $g_4$ that we construct from the dilaton theories $(g_i, \phi_i)$ has some interesting properties. It turns out (outside of the JT limit above) that the self-dual and anti-self-dual parts of the Weyl tensor are guaranteed to be equal and of Petrov type-$D$. By a theorem of Derdzi\'nski \cite{derdzinski_self-dual_1983}, $g_4$ is immediately conformal to a K\"ahler metric and will also possess a Killing vector. Alternatively since the $2+2$ product is already naturally K\"ahler, $g_4$ is conformal to this structure by definition. One would like to understand how these structures are related and ultimately the conformal metrics agree up to a scale. These facts can be expressed succinctly in terms of the dilatons and are interconnected with the theories possessing, independently, Poisson brackets.  

\subsection{Conformally K\"ahler}
On both of our factors, we can introduce on their respective tangent bundles a rotation $j_i$ by $\pi/2$. Naturally then $j_i^2 = -\text{id}$ and we have a pair of complex structures. The dilaton Hessian equation on each surface (\ref{Metric_EOM}) gives us the following vector fields:
\begin{equation}\label{Killing_Field_Factor}
    X_i = j_i  (d\phi)^{\#}, \quad \nabla_Y X_i = \frac{1}{2} V_i(\phi_i) j_i Y,
\end{equation}
which are by construction Killing, $\mathcal{L}_{X_i} g_i = 0$. Denoting $v_i$ the volume form on both factors, we have the following identity
\begin{equation}\label{Hamiltonain_Factor}
    \iota_{X_i} v_i = - d\phi_i.
\end{equation}
Consequently, each dilaton is the Hamiltonian for the isometry it generates. The two Killing vector fields $X_i$ lift up to commuting vector fields on the product $g_F \oplus g_B$ and, since they preserve $\Omega = \phi_F + \phi_B$, are Killing for $g_4$.

The product metric $\overline{g}$ is K\"ahler in either orientation, with
\begin{equation}\label{g_bar_Kahler}
    J_{\pm} = j_F \oplus (\pm j_B), \quad \omega_{\pm} = v_F \pm v_B.
\end{equation}
Furthermore, with respect to these K\"ahler forms the conformal factor itself is a Hamiltonian:
\begin{equation}\label{Killing_Vector_Pair}
    \iota_{X_F \pm X_B} \omega_{\pm} = -d\Omega.
\end{equation}
This means that the same function that rescales the product metric - understood as the addition of two dilatons - generates the sum/difference of its two isometries (depending on orientation). All in all then, $g_4$ is by definition (\ref{Conformal_Metric}) conformal to a K\"ahler metric.

There is a second (pair of) conformally K\"ahler structure(s) for $g_4$ that exists for a different reason. Since $\mathcal{M}$ is a 4-manifold, the space of 2-forms admits a orthogonal product structure and decomposes into two 3-dimensional subspaces: the self-dual and anti-self-dual 2-forms \cite{krasnov_formulations_2020, atiyah_self-duality_1978}
\begin{equation}\label{2_Form_Split}
    \Lambda^2 = \Lambda^+ \oplus \Lambda^-.
\end{equation}
With $e^1, e^2$ labeling fiber bases and $e^3, e^4$ the base, $E^a = \Omega^{-1} e^a$ is $g_4$-orthonormal. We can then introduce chiral bases for (\ref{2_Form_Split}), given by
\begin{equation}\label{2_Form_Basis}
    \Sigma^1_{\pm} = E^{12} \pm E^{34}, \quad \Sigma^2_{\pm} = E^{13} \mp E^{24}, \quad \Sigma^3_{\pm} = E^{14} \pm E^{23},
\end{equation}
where $E^{ab} = E^a \wedge E^b$ \cite{hughes_warped_2026}. This basis satisfies $\star\Sigma^i_{\pm} = \pm \Sigma^i_{\pm}$. Notice in particular that
\begin{equation}\label{Sigma_1_Form}
    \Sigma^1_{\pm} = \Omega^{-2} (v_F \pm v_B) = \Omega^{-2}\omega_{\pm}.
\end{equation}
The bulk manifold is Einstein, which means that the curvature of the self-dual component of the Levi-Civita connection is self-dual as a 2-form \cite{atiyah_self-duality_1978}: this is the content of the Plebanski field equation \cite{krasnov_plebanski_2011, hughes_plebanski_2026, plebanski_separation_1977}
\begin{equation}
    F^i_{\pm}(A^i_{\pm}) = \bigg(W^{ij}_{\pm} + \frac{\Lambda}{3} \delta^{ij}\bigg) \Sigma^j_{\pm}.
\end{equation}
Using this, together with the dilaton equations (\ref{Dilaton_EOM}) and the Einstein condition on the potentials (\ref{Einstein_Cond_Potential}) we see that
\begin{equation}\label{Weyl_Expression}
    W_{\pm}[g_4] = \frac{c\Omega^3}{6} \text{diag}(2,-1,-1).
\end{equation}

Derdzinski's theorem guarantees (in part) that Einstein metrics with $W^{\pm}$ of type-D will be conformal to a K\"ahler metric. The simple eigenform and the magnitude of the repeated eigenvalue determine the conformal rescaling that make this possible \cite{adamo_schwarzschild_2026, krasnov_kerr_2025, apostolov_ambitoric_2016}. To spell this out, the endomorphism $\tilde{J}_{\pm}$ defined via
\begin{equation}
    g_4(\tilde{J}_\pm U, V) = \Sigma^1_{\pm} (U, V)
\end{equation}
is an almost complex structure, $\tilde{J}^2_{\pm} = -\text{id}$. Using the natural basis identified in (\ref{2_Form_Basis}), it in fact follows that 
\begin{equation}
    \tilde{J}_{\pm} = J_{\pm},
\end{equation}
meaning that the complex structures identified here are equivalent.
To construct the associated K\"ahler metric, we need a closed 2-form that we can identify with the K\"ahler form. This can be built from $\Sigma^1_{\pm}$ and $q = c\Omega^3/6$ as follows (using here the Bianchi identity $d^A F = 0$):
\begin{equation}
    2 dq \wedge \Sigma^1_{\pm} + 3q d\Sigma^1_{\pm} = 0 \quad \Rightarrow \quad  d\big( \vert q\vert^{\frac{2}{3}} \Sigma^1_{\pm}\big) = 0.
\end{equation}
This gives us the K\"ahler form $\omega_{K,\pm}$
\begin{equation}
    \omega_{K,\pm} = \vert q\vert^{\frac{2}{3}} \Sigma^1_{\pm} = \bigg\vert \frac{c}{6}\bigg\vert^{\frac{2}{3}} \omega_{\pm}.
\end{equation}
With this, we can construct the K\"ahler metric $g_{K,\pm}$
\begin{equation}
    g_{K,\pm} = \omega_{K,\pm}  (U, J_{\pm} V)
\end{equation}
from which we obtain the following relation between the conformal structures
\begin{equation}
    g_{K,\pm} = \bigg\vert \frac{c\Omega^3}{6}\bigg\vert^{\frac{2}{3}} g_4 = \bigg\vert \frac{c}{6}\bigg\vert^{\frac{2}{3}} \overline{g}.
\end{equation}
We can see then that the Derdzi\'ski approach exists by virtue of the quadratic term in the dilaton potential (\ref{Einstein_Condition_Potentials}), the presence of which is a consequence of enforcing the Einstein condition on $\mathcal{M}$. This K\"ahler structure collapses in the limit $c \to 0$, which as we have seen corresponds to the transition to a JT gravity whereby the Weyl curvature (\ref{Weyl_Expression}) becomes type-O and we have a symmetric space. Nevertheless, a K\"ahler structure still exists in this limit precisely because $g_4$ remains conformal to a $2 + 2$ product (\ref{g_bar_Kahler}). The dilaton theories therefore control the conformal structure of the space they construct.

For $c\neq 0$, the conformal K\"ahler structure from Derdzinski's theorem also implies the existence of a Killing vector \cite{krasnov_kerr_2025}. This results from contracting the simple Weyl eigen-form with the field to obtain $d(\vert q\vert^{-\frac{1}{3}})$. Recall that $q = c\Omega^3/6$, so $\vert q\vert^{-\frac{1}{3}}$ is proportional to $\Omega^{-1}$. Using then (\ref{Sigma_1_Form}) and (\ref{Killing_Vector_Pair}), we have
\begin{equation}
    \iota_{X_F \pm X_B} \Sigma^1_{\pm} = -\Omega^{-2} d\Omega = d(\Omega^{-1}).
\end{equation}
So, the two chiral Killing fields are therefore recovered from the sum and difference of the dilaton-generated Killing fields, which also define isometries through (\ref{Killing_Vector_Pair}).

\subsection{Poisson Brackets and Casimirs}
The Hamiltonians introduced above are a function of the four-dimensional product. However, the first-order formulation of each respective dilaton theory also has a Poisson bracket on its own three-dimensional target space. This bracket gives us a geometric interpretation of the conserved quantity $C_i$ in (\ref{Cosmological_Constant}).

From (\ref{Hamiltonain_Factor}), a field configuration can be thought of as a map from the two-dimensional factor surface to a three-dimensional target with coordinates ($u,p_1,p_2$). At each point on the surface, $u$ gives the dilaton value while $p_1,p_2$ encode its first derivatives in a local frame. The three coordinate brackets that specify the Poisson structure \cite{ikeda_general_1993, ikeda_two-dimensional_1994, schaller_poisson_1994} are given by (suppressing for a moment the factor index)
\begin{equation}
    \{u, p_1\} = p_2, \quad \{u, p_2\} = -p_1, \quad \{p_1,p_2\} = -\frac{1}{2}V(u).
\end{equation}
We can now reintroduce the primitive $W(u)$ (\ref{Primitive}) with $W' = V$. Setting $\mathcal{C} = p_1^2 + p_2^2 - W(u)$, we have that 
\begin{equation}
    \{\mathcal{C}, u\} = \{\mathcal{C}, p_1\} = \{\mathcal{C}, p_2\} = 0.
\end{equation}
That is, the function $\mathcal{C}$ Poisson commutes with all three coordinates; it is consequently a \textit{Casimir function} \cite{grumiller_dilaton_2002, strobl_gravity_2000}. In an orthonormal coframe ($e^1,e^2$) on the factor surface, the first-order equation for $u = \phi$ reads
\begin{equation}
    d\phi = -p_2 e^1 + p_1 e^2,
\end{equation}
which means
\begin{equation}
    p_1^2 + p_2^2 = \vert d\phi\vert_g^2
\end{equation}
when evaluated on a solution. The point is that when we now evaluate the Casimir $\mathcal{C}$ on that solution, we find
\begin{equation}
    \mathcal{C}_i\big\vert_{\text{solution}} = \vert d\phi\vert_{g_i}^2 - W_i(\phi_i) = C_i.
\end{equation}
So the conserved quantities in (\ref{Cosmological_Constant}) that combine to construct the four-dimensional bulk cosmological constant have their origin in the Casmir's of each respective dilaton theory. One way we can think about this is that each factor theory has a target foliated locally by symplectic leaves on its regular part, where the value of the Casmir labels the leaves. By combining two such theories to fix some bulk value of $\Lambda$, we are effectively asking for pairs of such leaves, one from each target, whose labels have the required sum $C_F + C_B = -\Lambda/3$.

The Hamiltonian approach to the factors and the existence of the associated isometries allows for a particularly succinct form for the conformal product metric (\ref{Conformal_Metric}). Indeed, on a local patch we can use coordinates adapted to its Killing field (\ref{Killing_Field_Factor}). Use the dilaton $\phi_i$ to label its level curves and let $\theta_i$ be the flow parameter of the Killing field $X_i$ along those curves, so that $X_i = \partial_{\theta}$. Choosing $\theta_i = 0$ along a curve orthogonal to the Killing orbits gives orthogonal coordinates, since the flow preserves the metric. Introducing the notation 
\begin{equation}
    N_i(\phi_i) = \vert d\phi_i\vert_{g_i}^2 = W_i(\phi_i) + C_i
\end{equation}
we have
\begin{equation}
    g_i = \frac{d\phi_i^2}{N_i(\phi_i)} + \epsilon_i N_i(\phi_i) \; d\theta^2_i,
\end{equation}
where we have introduced $\epsilon_i$ (for the purposes of the next section) to denote $\epsilon_i = +1$ for a Riemannian factor and $\epsilon_i = -1$ on a Lorentzian patch where $d\phi_i$ is spacelike. With the conformal factor of the bulk identified with the sum of the dilatons, $g_4$ takes the form
\begin{equation}
    g_4 = \frac{1}{(\phi_F + \phi_B)^2} \sum_{i = F,B} \bigg[ \frac{d\phi_i^2}{N_i(\phi_i)} + \epsilon_i N_i(\phi_i)\;  d\theta^2_i\bigg]
\end{equation}

\subsection{Example: C-Metrics}
Up to now the discussion has been quite abstract and focused primarily on the conditions a pair of dilaton theories must satisfy in order to provide a solution to the vacuum Einstein equations via the construction of a $2+2$ conformal metric. It would be useful to consider an example spacetime to help visualize how the mechanism takes place. A simple one proves to be the C-Metric with a cosmological constant, or what is equivalently an accelerating Schwarzschild-de Sitter black hole \cite{plebanski_rotating_1976, appels_thermodynamics_2016}. It is surprising to the authors that this is possible. Schwarzschild is one of the most important solutions in GR and has recently been demonstrated (through advanced techniques involving quadrics and the Taub-NUT instanton \cite{araneda_twistor_2023, kim_newman-janis_2026, kim_single_2025}) to have its origin (despite \textit{not} being self-dual) in Twistor theory \cite{adamo_schwarzschild_2026}. Giving this solution an acceleration, one finds instead a description in terms of a pair of two-dimensional gravity theories.

Suppose then that we take a Riemannian fiber and a Lorentzian base with the following matched potentials
\begin{equation}
    V_F(\phi_F) = -2\phi_F - 6m\phi_F^2, \quad V_B(\phi_B) = 2\phi_B - 6m\phi_B^2
\end{equation}
(namely the choice $b = 0, \kappa = 1$ and $c = 6m$ in (\ref{Einstein_Condition_Potentials})). This gives us 
\begin{equation}
    N_F(\phi_F) = C_F - \phi_F^2 - 2m\phi_F^3, \quad N_B(\phi_B) = C_B + \phi_B^2 - 2m\phi_B^3.
\end{equation}
Each $C_i$ is chosen by selecting the corresponding symplectic leaf of the dilaton theory. On a static patch where $\vert d\phi_i\vert_{g_i}^2 > 0$ and $\phi_F + \phi_B \neq 0$, we have
\begin{equation}
    g_4 = \frac{1}{(\phi_F + \phi_B)^2} \bigg[ \frac{d\phi_F^2}{N_F(\phi_F)}  + N_F(\phi_F) d\theta^2_F  \\+  \frac{d\phi_B^2}{N_B(\phi_B)} - N_B(\phi_B) d\theta_B^2\bigg]
\end{equation}
On shell for the dilaton theories, this metric satisfies the vacuum Einstein equations with 
\begin{equation}
    \Lambda = -3(C_F + C_B).
\end{equation}
In order to identify this metric, let $C_F > 0$ and define $A = \sqrt{C_F}$. Introducing the coordinates
\begin{equation}
    x = \frac{\phi_F}{A}, \quad y = -\frac{\phi_B}{A}, \quad \varphi = A\theta_F, \quad t = A\theta_B
\end{equation}
we see that
\begin{equation}
    \phi_F + \phi_B = A(x-y), \quad N_F(Ax) = A^2 P(x), \quad N_B(-Ay) = -A^2Q(y) 
\end{equation}
where
\begin{equation}
    P(z) = 1 - z^2 - 2mAz^3, \quad Q(z) = P(z) + \frac{\Lambda}{3A^2}.
\end{equation}
This allows us to rewrite the metric as follows
\begin{equation}
    g_4 = \frac{1}{A^2(x-y)^2}\bigg[ \frac{dx^2}{P(x)} + P(x) d\varphi^2 - \frac{dy^2}{Q(y)} + Q(y) dt^2 \bigg],
\end{equation}
which is the C-metric with a cosmological constant \cite{chen_new_2015}.

The most interesting part of this construction is how the Poisson structure ends up controlling the four-dimensional geometry. It is possible to interpolate between the Ricci-flat sector (pure accelerating Schwarzschild) and the metric above by simply shifting the solution data (at fixed $m$ and $A$) via
\begin{equation}
    C_B = -A^2 \quad \longmapsto \quad C_B = -A^2 - \frac{\Lambda}{3}.
\end{equation}
This shifts the polynomial whose roots locate the Killing horizons. From the product viewpoint then, the change in the four-dimensional cosmological constant is a change in which Lorentzian dilaton solution is paired with the fiber one.

\section{Discussion}
In the C-metric example above we are able to distinguish what it means to chose a factor theory versus to chose its solutions: at fixed $m$ and $A$, the two dilaton potentials and the fiber solution can be held fixed. Then, by changing the Casimir $C_B$ of the Lorentzian base we can change the bulk cosmological constant by $\Delta \Lambda = -3\Delta C_B$. This means that within this family, the same pair of dilaton theories therefore gives vacuum metrics with different cosmological constants (including Ricci-flat $\Lambda = 0$) through a different pairing of their solutions. 

There are a number of extensions one can consider from what has been developed in this work. For instance, although we chose to focus on conformal products, the ideas extend naturally to \textit{conformal warped products} \cite{kuhnel_conformally_2016}
\begin{equation}
    g_4 = \Omega^{-2} \big( g_F \oplus f^2 g_B\big).
\end{equation}
This allows one to keep the best elements of the dilaton approach while retaining a much larger class of interesting solutions, including Schwarzschild (in the limit where only one dilaton varies). Recent work has shown how generalized two-dimensional dilaton theories arise from higher-dimensional gravity by warped-product reduction \cite{borissova_all_2026}, while spherical reductions more generally were discussed in \cite{grumiller_dilaton_2002}. A single JT gravity can also arise naturally from the near horizon limit of the Nariai black hole \cite{maldacena_two_2021}. Alternatively one could consider $3+1$ splits and ask which lower-dimensional field equations when one factor is three-dimensional. There is some precedent here, as compactifying four-dimensional gravity often yields three-dimensional solutions \cite{choquet-bruhat_future_2001, lemos_three_1995}.

Actually, while we were interested in the case in which we recover vacuum GR in the bulk (which is what picks out the dilatons), one can imagine alternatives. It might prove interesting to consider what types of four geometries can result from, for instance, CGHS models \cite{callan_evanescent_1992} instead, or to have conformal products that satisfy various $f(R)$ theories instead. Conformal products that are instead \textit{almost Einstein} might also be worth attacking from this perspective \cite{rod_gover_almost_2010}.  

From exploring $2+2$ conformal product Einstein manifolds one arrives at a picture where a pair of dilaton theories generate the bulk isometries of a four-dimensional Einstein space, while their respective Poisson structures (through their Casimir values) fix the bulk cosmological constant. Of course, since quantum gravity in two dimensions offers a number of unique perspectives on how to approach the problem in four dimensions \cite{louis-martinez_exact_1994, banks_two-dimensional_1991, kummer_exact_1997, alekseev_path_1989, verlinde_conformal_1990}, the construction considered here raises some questions about will happen when both of the factor theories are in fact quantized. It is possible that the constraint (\ref{Cosmological_Constant}) on the Casimirs could be implemented as a constraint on pairs of quantum states, for example.

\section*{Funding}
Fedor V. Kusmartsev acknowledges support from the Thousand Talents Program and the President's International Fellowship Initiative of the Chinese Academy of Sciences Awards.

\section*{Conflict of Interest}
The authors of this work declare that they have no conflicts of interest.

\section*{References}
\bibliographystyle{iopart-num-doi}
\bibliography{JT_Conformal}

@article{ho_einstein_2025,
	title = {Einstein structure of four-manifolds},
	volume = {217},
	issn = {0393-0440},
	url = {https://www.sciencedirect.com/science/article/pii/S0393044025002049},
	doi = {10.1016/j.geomphys.2025.105620},
	urldate = {2026-01-19},
	journal = {Journal of Geometry and Physics},
	author = {Ho, Jeongwon and Kim, Kyung Kiu and Yang, Hyun Seok},
	month = nov,
	year = {2025},
	pages = {105620},
}

@book{besse_einstein_1987,
	address = {Berlin, Heidelberg},
	title = {Einstein {Manifolds}},
	copyright = {http://www.springer.com/tdm},
	isbn = {978-3-540-74120-6 978-3-540-74311-8},
	url = {http://link.springer.com/10.1007/978-3-540-74311-8},
	doi = {10.1007/978-3-540-74311-8},
	urldate = {2026-02-05},
	publisher = {Springer},
	author = {Besse, Arthur L.},
	year = {1987},
}

@article{atiyah_self-duality_1978,
	title = {Self-{Duality} in {Four}-{Dimensional} {Riemannian} {Geometry}},
	volume = {362},
	url = {http://www.jstor.org/stable/79638},
	language = {en},
	number = {1711},
	journal = {Proceedings of the Royal Society of London. Series A, Mathematical and Physical Sciences},
	author = {Atiyah, M. F. and Hitchin, N. J. and Singer, I. M.},
	year = {1978},
	pages = {425--461},
}

@article{urbantke_integrability_1984,
	title = {On integrability properties of {SU} (2) {Yang}–{Mills} fields. {I}. {Infinitesimal} part},
	volume = {25},
	issn = {0022-2488},
	url = {https://pubs.aip.org/aip/jmp/article/25/7/2321/226520/On-integrability-properties-of-SU-2-Yang-Mills},
	doi = {10.1063/1.526402},
	language = {en},
	number = {7},
	urldate = {2026-02-09},
	journal = {Journal of Mathematical Physics},
	publisher = {AIP Publishing},
	author = {Urbantke, H.},
	month = jul,
	year = {1984},
	pages = {2321--2324},
}

@misc{anderson_survey_2009,
	title = {A survey of {Einstein} metrics on 4-manifolds},
	url = {http://arxiv.org/abs/0810.4830},
	doi = {10.48550/arXiv.0810.4830},
	urldate = {2026-04-14},
	publisher = {arXiv},
	author = {Anderson, Michael T.},
	month = sep,
	year = {2009},
	note = {arXiv:0810.4830 [math]},
}

@article{chern_simple_1944,
	title = {A {Simple} {Intrinsic} {Proof} of the {Gauss}-{Bonnet} {Formula} for {Closed} {Riemannian} {Manifolds}},
	volume = {45},
	issn = {0003-486X},
	url = {https://www.jstor.org/stable/1969302},
	doi = {10.2307/1969302},
	number = {4},
	urldate = {2026-04-23},
	journal = {Annals of Mathematics},
	publisher = {[Annals of Mathematics, Trustees of Princeton University on Behalf of the Annals of Mathematics, Mathematics Department, Princeton University]},
	author = {Chern, Shiing-Shen},
	year = {1944},
	pages = {747--752},
}

@article{kim_warped_2006,
	title = {Warped products and {Einstein} metrics},
	volume = {39},
	issn = {0305-4470},
	url = {https://doi.org/10.1088/0305-4470/39/20/L06},
	doi = {10.1088/0305-4470/39/20/L06},
	language = {en},
	number = {20},
	urldate = {2026-05-07},
	journal = {Journal of Physics A: Mathematical and General},
	author = {Kim, Seongtag},
	month = may,
	year = {2006},
	pages = {L329},
}

@article{carot_geometry_1993,
	title = {On the geometry of warped spacetimes},
	volume = {10},
	issn = {0264-9381},
	url = {https://doi.org/10.1088/0264-9381/10/3/007},
	doi = {10.1088/0264-9381/10/3/007},
	language = {en},
	number = {3},
	urldate = {2026-05-18},
	journal = {Classical and Quantum Gravity},
	author = {Carot, J. and Costa, J. da},
	month = mar,
	year = {1993},
	pages = {461},
}

@book{krasnov_formulations_2020,
	address = {Cambridge},
	series = {Cambridge {Monographs} on {Mathematical} {Physics}},
	title = {Formulations of {General} {Relativity}: {Gravity}, {Spinors} and {Differential} {Forms}},
	isbn = {978-1-108-48164-9},
	shorttitle = {Formulations of {General} {Relativity}},
	url = {https://www.cambridge.org/core/books/formulations-of-general-relativity/1C561017F604EB7259025CB2BB8BA5BA},
	doi = {10.1017/9781108674652},
	urldate = {2026-06-02},
	publisher = {Cambridge University Press},
	author = {Krasnov, Kirill},
	year = {2020},
}

@article{plebanski_separation_1977,
	title = {On the separation of {Einsteinian} substructures},
	volume = {18},
	issn = {0022-2488},
	url = {https://doi.org/10.1063/1.523215},
	doi = {10.1063/1.523215},
	number = {12},
	urldate = {2026-06-02},
	journal = {Journal of Mathematical Physics},
	author = {Plebański, Jerzy F.},
	month = dec,
	year = {1977},
	pages = {2511--2520},
}

@book{kroon_conformal_2023,
	address = {Cambridge},
	title = {Conformal {Methods} in {General} {Relativity}},
	isbn = {978-1-009-29134-7},
	url = {https://www.cambridge.org/core/books/conformal-methods-in-general-relativity/72AC946BEF2C74BD5D0AB790B31FAEB7},
	doi = {10.1017/9781009291309},
	urldate = {2026-06-03},
	publisher = {Cambridge University Press},
	author = {Kroon, Juan A. Valiente},
	year = {2023},
}

@book{oneill_semi-riemannian_1983,
	address = {San Diego, CA},
	series = {Pure and {Applied} {Mathematics}},
	title = {Semi-{Riemannian} {Geometry} with {Applications} to {Relativity}},
	volume = {103},
	isbn = {978-0-12-526740-3},
	publisher = {Academic Press},
	author = {O'Neill, Barrett},
	year = {1983},
}

@article{krasnov_plebanski_2011,
	title = {Plebański formulation of general relativity: a practical introduction},
	volume = {43},
	issn = {1572-9532},
	shorttitle = {Plebański formulation of general relativity},
	url = {https://doi.org/10.1007/s10714-010-1061-x},
	doi = {10.1007/s10714-010-1061-x},
	language = {en},
	number = {1},
	urldate = {2026-06-03},
	journal = {General Relativity and Gravitation},
	author = {Krasnov, Kirill},
	month = jan,
	year = {2011},
	pages = {1--15},
}

@misc{hughes_plebanski_2026,
	title = {On the {Plebanski} {Formulation} with {Energy} {Momentum}},
	url = {http://arxiv.org/abs/2606.20042},
	doi = {10.48550/arXiv.2606.20042},
	urldate = {2026-07-08},
	publisher = {arXiv},
	author = {Hughes, Jack C. M. and Beek, Joudy F. Jamal and Kusmartsev, Fedor V.},
	month = jun,
	year = {2026},
	note = {arXiv:2606.20042 [gr-qc]},
}

@misc{adamo_schwarzschild_2026,
	title = {Schwarzschild black holes from twistor space},
	url = {http://arxiv.org/abs/2607.06236},
	doi = {10.48550/arXiv.2607.06236},
	urldate = {2026-07-20},
	publisher = {arXiv},
	author = {Adamo, Tim and Araneda, Bernardo and Seet, Sean and Sharma, Atul},
	month = jul,
	year = {2026},
	note = {arXiv:2607.06236 [hep-th]
version: 1},
}

@article{krasnov_kerr_2025,
	title = {Kerr metric from two commuting complex structures},
	volume = {42},
	issn = {0264-9381},
	url = {https://doi.org/10.1088/1361-6382/adb531},
	doi = {10.1088/1361-6382/adb531},
	language = {en},
	number = {6},
	urldate = {2026-07-20},
	journal = {Classical and Quantum Gravity},
	publisher = {IOP Publishing},
	author = {Krasnov, Kirill and Shaw, Adam},
	month = mar,
	year = {2025},
	pages = {065013},
}

@article{atiyah_twistor_2017,
	title = {Twistor theory at fifty: from contour integrals to twistor strings},
	volume = {473},
	issn = {1364-5021},
	shorttitle = {Twistor theory at fifty},
	url = {https://doi.org/10.1098/rspa.2017.0530},
	doi = {10.1098/rspa.2017.0530},
	number = {2206},
	urldate = {2026-07-23},
	journal = {Proceedings of the Royal Society A: Mathematical, Physical and Engineering Sciences},
	author = {Atiyah, Michael and Dunajski, Maciej and Mason, Lionel J.},
	month = oct,
	year = {2017},
	pages = {20170530},
}

@article{derdzinski_self-dual_1983,
	title = {Self-dual {Kähler} manifolds and {Einstein} manifolds of dimension four},
	volume = {49},
	url = {http://www.numdam.org/item/CM_1983__49_3_405_0/},
	language = {en},
	number = {3},
	journal = {Compositio Mathematica},
	publisher = {Martinus Nijhoff Publishers},
	author = {Derdziński, Andrzej},
	year = {1983},
	mrnumber = {707181},
	pages = {405--433},
}

@article{penrose_nonlinear_1976,
	title = {Nonlinear gravitons and curved twistor theory},
	volume = {7},
	issn = {1572-9532},
	url = {https://doi.org/10.1007/BF00762011},
	doi = {10.1007/BF00762011},
	language = {en},
	number = {1},
	urldate = {2026-08-11},
	journal = {General Relativity and Gravitation},
	author = {Penrose, Roger},
	month = jan,
	year = {1976},
	pages = {31--52},
}

@article{adamo_graviton_2026,
	title = {Graviton scattering on self-dual black holes},
	volume = {43},
	issn = {0264-9381},
	url = {https://doi.org/10.1088/1361-6382/ae4a7a},
	doi = {10.1088/1361-6382/ae4a7a},
	language = {en},
	number = {5},
	urldate = {2026-08-12},
	journal = {Classical and Quantum Gravity},
	publisher = {IOP Publishing},
	author = {Adamo, Tim and Bogna, Giuseppe and Mason, Lionel and Sharma, Atul},
	month = mar,
	year = {2026},
	pages = {055005},
}

@article{kim_single_2025,
	title = {Single {Kerr}-{Schild} metric for {Taub}-{NUT} instanton},
	volume = {111},
	url = {https://link.aps.org/doi/10.1103/PhysRevD.111.L021703},
	doi = {10.1103/PhysRevD.111.L021703},
	number = {2},
	urldate = {2026-08-12},
	journal = {Physical Review D},
	publisher = {American Physical Society},
	author = {Kim, Joon-Hwi},
	month = jan,
	year = {2025},
	pages = {L021703},
}

@misc{adamo_dual_2026,
	title = {The dual twistor theory of self-dual black holes},
	url = {https://arxiv.org/abs/2601.05037v1},
	language = {en},
	urldate = {2026-08-12},
	journal = {arXiv.org},
	author = {Adamo, Tim and Araneda, Bernardo and Seet, Sean},
	month = jan,
	year = {2026},
}

@misc{araneda_hyper-kahler_2023,
	title = {Hyper-{Kähler} instantons, symmetries, and flat spaces},
	url = {http://arxiv.org/abs/2312.16136},
	doi = {10.48550/arXiv.2312.16136},
	urldate = {2026-08-18},
	publisher = {arXiv},
	author = {Araneda, Bernardo},
	month = dec,
	year = {2023},
	note = {arXiv:2312.16136 [math.DG]
version: 1},
}

@article{kim_newman-janis_2026,
	title = {Newman-{Janis} {Algorithm} from {Taub}-{Newman}-{Unti}-{Tamburino} {Instantons}},
	volume = {136},
	url = {https://link.aps.org/doi/10.1103/g6nl-1fbn},
	doi = {10.1103/g6nl-1fbn},
	number = {23},
	urldate = {2026-09-15},
	journal = {Physical Review Letters},
	publisher = {American Physical Society},
	author = {Kim, Joon-Hwi},
	month = jun,
	year = {2026},
	pages = {231401},
}

@article{plebanski_rotating_1976,
	title = {Rotating, charged, and uniformly accelerating mass in general relativity},
	volume = {98},
	issn = {0003-4916},
	url = {https://www.sciencedirect.com/science/article/pii/0003491676902402},
	doi = {10.1016/0003-4916(76)90240-2},
	number = {1},
	urldate = {2026-09-15},
	journal = {Annals of Physics},
	author = {Plebanski, J. F and Demianski, M},
	month = may,
	year = {1976},
	pages = {98--127},
}

@article{adamo_scattering_2023,
	title = {Scattering on self-dual {Taub}-{NUT}},
	volume = {41},
	issn = {0264-9381},
	url = {https://doi.org/10.1088/1361-6382/ad12ee},
	doi = {10.1088/1361-6382/ad12ee},
	language = {en},
	number = {1},
	urldate = {2026-09-15},
	journal = {Classical and Quantum Gravity},
	publisher = {IOP Publishing},
	author = {Adamo, Tim and Bogna, Giuseppe and Mason, Lionel and Sharma, Atul},
	month = dec,
	year = {2023},
	pages = {015030},
}

@article{araneda_twistor_2023,
	title = {Twistor quadrics and black holes},
	volume = {108},
	doi = {10.1103/PhysRevD.108.044040},
	number = {4},
	journal = {Physical Review D},
	author = {Araneda, Bernardo},
	year = {2023},
}

@article{apostolov_ambitoric_2016,
	chapter = {Journal für die reine und angewandte Mathematik},
	title = {Ambitoric geometry {I}: {Einstein} metrics and extremal ambikähler structures},
	volume = {2016},
	copyright = {De Gruyter expressly reserves the right to use all content for commercial text and data mining within the meaning of Section 44b of the German Copyright Act.},
	issn = {1435-5345},
	shorttitle = {Ambitoric geometry {I}},
	url = {https://www.degruyterbrill.com/document/doi/10.1515/crelle-2014-0060/html?lang=en},
	doi = {10.1515/crelle-2014-0060},
	language = {en},
	number = {721},
	urldate = {2026-09-15},
	journal = {Journal für die reine und angewandte Mathematik (Crelles Journal)},
	publisher = {De Gruyter},
	author = {Apostolov, Vestislav and Calderbank, David M. J. and Gauduchon, Paul},
	month = dec,
	year = {2016},
	pages = {109--147},
}

@misc{kim_incidence_2026,
	title = {Incidence {Relations} for {Self}-{Dual} {Black} {Holes}},
	url = {http://arxiv.org/abs/2608.07774},
	doi = {10.48550/arXiv.2608.07774},
	urldate = {2026-09-16},
	publisher = {arXiv},
	author = {Kim, Joon-Hwi},
	month = aug,
	year = {2026},
	note = {arXiv:2608.07774 [hep-th]},
}

@article{kuhnel_conformally_2016,
	title = {Conformally {Einstein} product spaces},
	volume = {49},
	issn = {0926-2245},
	url = {https://www.sciencedirect.com/science/article/pii/S092622451630064X},
	doi = {10.1016/j.difgeo.2016.07.005},
	urldate = {2026-12-16},
	journal = {Differential Geometry and its Applications},
	author = {Kühnel, Wolfgang and Rademacher, Hans-Bert},
	month = dec,
	year = {2016},
	pages = {65--96},
}

@article{chen_new_2015,
	title = {New form of the {C} metric with cosmological constant},
	volume = {91},
	shorttitle = {New form of the {\textless}span class="aps-inline-formula"{\textgreater}{\textless}math xmlns="http},
	doi = {10.1103/PhysRevD.91.064014},
	number = {6},
	journal = {Physical Review D},
	author = {Chen, Yu and Lim, Yen-Kheng and Teo, Edward},
	year = {2015},
}

@article{grumiller_dilaton_2002,
	title = {Dilaton gravity in two dimensions},
	volume = {369},
	issn = {0370-1573},
	url = {https://www.sciencedirect.com/science/article/pii/S0370157302002673},
	doi = {10.1016/S0370-1573(02)00267-3},
	number = {4},
	urldate = {2026-12-16},
	journal = {Physics Reports},
	author = {Grumiller, D. and Kummer, W. and Vassilevich, D. V.},
	month = oct,
	year = {2002},
	pages = {327--430},
}

@article{hughes_warped_2026,
	title = {Warped product {Einstein} manifolds in four dimensions},
	volume = {230},
	issn = {0393-0440},
	url = {https://www.sciencedirect.com/science/article/pii/S0393044026002378},
	doi = {10.1016/j.geomphys.2026.105987},
	urldate = {2026-12-16},
	journal = {Journal of Geometry and Physics},
	author = {Hughes, Jack C. M. and Beek, Joudy F. Jamal and Kusmartsev, Fedor V.},
	month = dec,
	year = {2026},
	pages = {105987},
}

@article{callan_evanescent_1992,
	title = {Evanescent black holes},
	volume = {45},
	url = {https://link.aps.org/doi/10.1103/PhysRevD.45.R1005},
	doi = {10.1103/PhysRevD.45.R1005},
	number = {4},
	urldate = {2026-12-16},
	journal = {Physical Review D},
	publisher = {American Physical Society},
	author = {Callan, Curtis G. and Giddings, Steven B. and Harvey, Jeffrey A. and Strominger, Andrew},
	month = feb,
	year = {1992},
	pages = {R1005--R1009},
}

@article{almheiri_models_2015,
	title = {Models of {AdS2} backreaction and holography},
	volume = {2015},
	issn = {1029-8479},
	url = {https://doi.org/10.1007/JHEP11(2015)014},
	doi = {10.1007/JHEP11(2015)014},
	language = {en},
	number = {11},
	urldate = {2026-12-16},
	journal = {Journal of High Energy Physics},
	author = {Almheiri, Ahmed and Polchinski, Joseph},
	month = nov,
	year = {2015},
	pages = {14},
}

@article{mertens_solvable_2023,
	title = {Solvable models of quantum black holes: a review on {Jackiw}–{Teitelboim} gravity},
	volume = {26},
	issn = {1433-8351},
	shorttitle = {Solvable models of quantum black holes},
	url = {https://doi.org/10.1007/s41114-023-00046-1},
	doi = {10.1007/s41114-023-00046-1},
	language = {en},
	number = {1},
	urldate = {2026-12-16},
	journal = {Living Reviews in Relativity},
	author = {Mertens, Thomas G. and Turiaci, Gustavo J.},
	month = jul,
	year = {2023},
	pages = {4},
}

@article{maldacena_eternal_2003,
	title = {Eternal black holes in anti-de {Sitter}},
	volume = {2003},
	issn = {1126-6708},
	url = {https://doi.org/10.1088/1126-6708/2003/04/021},
	doi = {10.1088/1126-6708/2003/04/021},
	language = {en},
	number = {04},
	urldate = {2026-12-16},
	journal = {Journal of High Energy Physics},
	author = {Maldacena, Juan},
	month = apr,
	year = {2003},
	pages = {021},
}

@article{gibbons_gravitational_1978,
	title = {Gravitational multi-instantons},
	volume = {78},
	issn = {0370-2693},
	url = {https://www.sciencedirect.com/science/article/pii/0370269378904781},
	doi = {10.1016/0370-2693(78)90478-1},
	number = {4},
	urldate = {2026-12-16},
	journal = {Physics Letters B},
	author = {Gibbons, G. W. and Hawking, S. W.},
	month = oct,
	year = {1978},
	pages = {430--432},
}

@article{jones_minitwistor_1985,
	title = {{MINITWISTOR} {SPACES} {AND} {EINSTEIN}-{WEYL} {SPACES}},
	volume = {2},
	issn = {0264-9381},
	url = {https://ora.ox.ac.uk/objects/uuid%3Abb8a19b7-1464-4eae-a4de-f581d39fa56b?utm_},
	language = {English},
	number = {4},
	urldate = {2026-12-16},
	journal = {CLASSICAL AND QUANTUM GRAVITY},
	author = {Jones, P. and Tod, K.},
	year = {1985},
}

@article{franchetti_monopoles_2016,
	title = {Monopoles, instantons, and the {Helmholtz} equation},
	volume = {57},
	issn = {0022-2488},
	url = {https://doi.org/10.1063/1.4955418},
	doi = {10.1063/1.4955418},
	number = {7},
	urldate = {2026-12-16},
	journal = {Journal of Mathematical Physics},
	author = {Franchetti, Guido and Maldonado, Rafael},
	month = jul,
	year = {2016},
	pages = {073502},
}

@book{dunajski_solitons_2024,
	title = {Solitons, {Instantons}, and {Twistors}},
	isbn = {978-0-19-887255-9},
	language = {en},
	publisher = {Oxford University Press},
	author = {Dunajski, Maciej},
	month = jul,
	year = {2024},
	note = {Google-Books-ID: WI8DEQAAQBAJ},
}

@article{appels_thermodynamics_2016,
	title = {Thermodynamics of {Accelerating} {Black} {Holes}},
	volume = {117},
	url = {https://link.aps.org/doi/10.1103/PhysRevLett.117.131303},
	doi = {10.1103/PhysRevLett.117.131303},
	number = {13},
	urldate = {2026-12-16},
	journal = {Physical Review Letters},
	publisher = {American Physical Society},
	author = {Appels, Michael and Gregory, Ruth and Kubizňák, David},
	month = sep,
	year = {2016},
	pages = {131303},
}

@article{krasnov_lorentzian_2024,
	title = {Lorentzian {Cayley} form},
	volume = {201},
	issn = {0393-0440},
	url = {https://www.sciencedirect.com/science/article/pii/S0393044024001128},
	doi = {10.1016/j.geomphys.2024.105211},
	urldate = {2026-12-16},
	journal = {Journal of Geometry and Physics},
	author = {Krasnov, Kirill},
	month = jul,
	year = {2024},
	pages = {105211},
}

@article{krasnov_general_2017,
	title = {General relativity from three-forms in seven dimensions},
	volume = {772},
	issn = {0370-2693},
	url = {https://www.sciencedirect.com/science/article/pii/S0370269317304926},
	doi = {10.1016/j.physletb.2017.06.025},
	urldate = {2026-12-16},
	journal = {Physics Letters B},
	author = {Krasnov, Kirill},
	month = sep,
	year = {2017},
	pages = {300--305},
}

@misc{hitchin_stable_2001,
	title = {Stable forms and special metrics},
	url = {https://arxiv.org/abs/math/0107101v1},
	language = {en},
	urldate = {2026-12-16},
	journal = {arXiv.org},
	author = {Hitchin, Nigel},
	month = jul,
	year = {2001},
}

@article{gerasimov_towards_2005,
	title = {Towards integrability of topological strings {I}: three-forms on {Calabi}-{Yau} manifolds},
	volume = {2004},
	issn = {1126-6708},
	shorttitle = {Towards integrability of topological strings {I}},
	url = {https://doi.org/10.1088/1126-6708/2004/11/074},
	doi = {10.1088/1126-6708/2004/11/074},
	language = {en},
	number = {11},
	urldate = {2026-12-16},
	journal = {Journal of High Energy Physics},
	author = {Gerasimov, Anton A. and Shatashvili, Samson L.},
	month = jan,
	year = {2005},
	pages = {074},
}

@article{moroianu_conformal_2026,
	title = {Conformal product structures on compact {Einstein} manifolds},
	volume = {103},
	issn = {0926-2245},
	url = {https://www.sciencedirect.com/science/article/pii/S0926224526000598},
	doi = {10.1016/j.difgeo.2026.102388},
	urldate = {2026-12-16},
	journal = {Differential Geometry and its Applications},
	author = {Moroianu, Andrei and Pilca, Mihaela},
	month = jun,
	year = {2026},
	pages = {102388},
}

@article{moroianu_einstein_2024,
	title = {Einstein metrics on conformal products},
	volume = {65},
	issn = {1572-9060},
	url = {https://doi.org/10.1007/s10455-024-09950-3},
	doi = {10.1007/s10455-024-09950-3},
	language = {en},
	number = {2},
	urldate = {2026-12-16},
	journal = {Annals of Global Analysis and Geometry},
	author = {Moroianu, Andrei and Pilca, Mihaela},
	month = mar,
	year = {2024},
	pages = {20},
}

@misc{jizba_direct_2026,
	title = {Direct product geometries in \$n\$-dimensional linear and quadratic gravity},
	url = {https://arxiv.org/abs/2611.12483v2},
	language = {en},
	urldate = {2026-12-16},
	journal = {arXiv.org},
	author = {Jizba, Petr and Lehečková, Tereza},
	month = nov,
	year = {2026},
}

@book{brown_lower_1988,
	title = {Lower {Dimensional} {Gravity}},
	isbn = {978-9971-5-0622-3},
	language = {en},
	publisher = {World Scientific},
	author = {Brown, John David},
	year = {1988},
}

@misc{saad_jt_2019,
	title = {{JT} gravity as a matrix integral},
	url = {http://arxiv.org/abs/1903.11115},
	doi = {10.48550/arXiv.1903.11115},
	urldate = {2026-12-17},
	publisher = {arXiv},
	author = {Saad, Phil and Shenker, Stephen H. and Stanford, Douglas},
	month = mar,
	year = {2019},
	note = {arXiv:1903.11115 [hep-th]},
}

@article{johnson_solving_2021,
	title = {Solving puzzles in deformed {JT} gravity: phase transitions and non-perturbative effects},
	volume = {2021},
	issn = {1029-8479},
	shorttitle = {Solving puzzles in deformed {JT} gravity},
	url = {https://doi.org/10.1007/JHEP04(2021)030},
	doi = {10.1007/JHEP04(2021)030},
	language = {en},
	number = {4},
	urldate = {2026-12-17},
	journal = {Journal of High Energy Physics},
	author = {Johnson, Clifford V. and Rosso, Felipe},
	month = apr,
	year = {2021},
	pages = {30},
}

@article{turiaci__2023,
	title = {\$\$ {\textbackslash}mathcal\{{N}\} \$\$= 2 {JT} supergravity and matrix models},
	volume = {2023},
	issn = {1029-8479},
	url = {https://doi.org/10.1007/JHEP12(2023)003},
	doi = {10.1007/JHEP12(2023)003},
	language = {en},
	number = {12},
	urldate = {2026-12-17},
	journal = {Journal of High Energy Physics},
	author = {Turiaci, Gustavo J. and Witten, Edward},
	month = dec,
	year = {2023},
	pages = {3},
}

@article{maxfield_path_2021,
	title = {The path integral of {3D} gravity near extremality; or, {JT} gravity with defects as a matrix integral},
	volume = {2021},
	issn = {1029-8479},
	url = {https://doi.org/10.1007/JHEP01(2021)118},
	doi = {10.1007/JHEP01(2021)118},
	language = {en},
	number = {1},
	urldate = {2026-12-17},
	journal = {Journal of High Energy Physics},
	author = {Maxfield, Henry and Turiaci, Gustavo J.},
	month = jan,
	year = {2021},
	pages = {118},
}

@article{turiaci_2d_2021,
	title = {{2D} dilaton-gravity, deformations of the minimal string, and matrix models},
	volume = {38},
	issn = {0264-9381},
	url = {https://doi.org/10.1088/1361-6382/ac25df},
	doi = {10.1088/1361-6382/ac25df},
	language = {en},
	number = {20},
	urldate = {2026-12-17},
	journal = {Classical and Quantum Gravity},
	publisher = {IOP Publishing},
	author = {Turiaci, Gustavo J and Usatyuk, Mykhaylo and Weng, Wayne W},
	month = sep,
	year = {2021},
	pages = {204001},
}

@article{chowdhury_sachdev-ye-kitaev_2022,
	title = {Sachdev-{Ye}-{Kitaev} models and beyond: {Window} into non-{Fermi} liquids},
	volume = {94},
	shorttitle = {Sachdev-{Ye}-{Kitaev} models and beyond},
	url = {https://link.aps.org/doi/10.1103/RevModPhys.94.035004},
	doi = {10.1103/RevModPhys.94.035004},
	number = {3},
	urldate = {2026-12-17},
	journal = {Reviews of Modern Physics},
	publisher = {American Physical Society},
	author = {Chowdhury, Debanjan and Georges, Antoine and Parcollet, Olivier and Sachdev, Subir},
	month = sep,
	year = {2022},
	pages = {035004},
}

@article{ikeda_general_1993,
	title = {General {Form} of {Dilaton} {Gravity} and {Nonlinear} {Gauge} {Theory}},
	volume = {90},
	issn = {0033-068X},
	url = {https://doi.org/10.1143/ptp/90.1.237},
	doi = {10.1143/ptp/90.1.237},
	number = {1},
	urldate = {2026-12-17},
	journal = {Progress of Theoretical Physics},
	author = {Ikeda, Noriaki and Izawa, Ken-Iti},
	month = jul,
	year = {1993},
	pages = {237--245},
}

@article{ikeda_two-dimensional_1994,
	title = {Two-{Dimensional} {Gravity} and {Nonlinear} {Gauge} {Theory}},
	volume = {235},
	issn = {0003-4916},
	url = {https://www.sciencedirect.com/science/article/pii/S0003491684711043},
	doi = {10.1006/aphy.1994.1104},
	number = {2},
	urldate = {2026-12-17},
	journal = {Annals of Physics},
	author = {Ikeda, N.},
	month = nov,
	year = {1994},
	pages = {435--464},
}

@article{schaller_poisson_1994,
	title = {Poisson {Structure} {Induced} ({Topological}) {Field} {Theories}},
	volume = {09},
	issn = {0217-7323, 1793-6632},
	url = {http://arxiv.org/abs/hep-th/9405110},
	doi = {10.1142/S0217732394002951},
	number = {33},
	urldate = {2026-12-17},
	journal = {Modern Physics Letters A},
	author = {Schaller, Peter and Strobl, Thomas},
	month = oct,
	year = {1994},
	note = {arXiv:hep-th/9405110},
	pages = {3129--3136},
}

@article{lemos_three_1995,
	title = {Three dimensional black holes and cylindrical general relativity},
	volume = {353},
	issn = {0370-2693},
	url = {https://www.sciencedirect.com/science/article/pii/037026939500533Q},
	doi = {10.1016/0370-2693(95)00533-Q},
	number = {1},
	urldate = {2026-12-17},
	journal = {Physics Letters B},
	author = {Lemos, JoséP. S.},
	month = jun,
	year = {1995},
	pages = {46--51},
}

@article{choquet-bruhat_future_2001,
	title = {Future {Global} in {Time} {Einsteinian} {Spacetimes} with {U}(1) {Isometry} {Group}},
	volume = {2},
	issn = {1424-0637},
	url = {https://doi.org/10.1007/s00023-001-8602-5},
	doi = {10.1007/s00023-001-8602-5},
	language = {en},
	number = {6},
	urldate = {2026-12-17},
	journal = {Annales Henri Poincaré},
	author = {Choquet-Bruhat, Y. and Moncrief, V.},
	month = dec,
	year = {2001},
	pages = {1007--1064},
}

@article{maldacena_two_2021,
	title = {Two dimensional nearly de {Sitter} gravity},
	volume = {2021},
	issn = {1029-8479},
	url = {https://doi.org/10.1007/JHEP01(2021)139},
	doi = {10.1007/JHEP01(2021)139},
	language = {en},
	number = {1},
	urldate = {2026-12-17},
	journal = {Journal of High Energy Physics},
	author = {Maldacena, Juan and Turiaci, Gustavo J. and Yang, Zhenbin},
	month = jan,
	year = {2021},
	pages = {139},
}

@article{borissova_all_2026,
	title = {All \${2D}\$ generalized dilaton theories from \$d{\textbackslash}ensuremath\{{\textbackslash}ge\}4\$ gravities},
	volume = {113},
	url = {https://link.aps.org/doi/10.1103/v3j1-j6jg},
	doi = {10.1103/v3j1-j6jg},
	number = {12},
	urldate = {2026-12-17},
	journal = {Physical Review D},
	publisher = {American Physical Society},
	author = {Borissova, Johanna},
	month = jun,
	year = {2026},
	pages = {124088},
}

@article{rod_gover_almost_2010,
	title = {Almost {Einstein} and {Poincaré}–{Einstein} manifolds in {Riemannian} signature},
	volume = {60},
	issn = {0393-0440},
	url = {https://www.sciencedirect.com/science/article/pii/S0393044009001715},
	doi = {10.1016/j.geomphys.2009.09.016},
	number = {2},
	urldate = {2026-12-17},
	journal = {Journal of Geometry and Physics},
	author = {Rod Gover, A.},
	month = feb,
	year = {2010},
	pages = {182--204},
}

@misc{strobl_gravity_2000,
	title = {Gravity in {Two} {Spacetime} {Dimensions}},
	url = {http://arxiv.org/abs/hep-th/0011240},
	doi = {10.48550/arXiv.hep-th/0011240},
	urldate = {2026-12-17},
	publisher = {arXiv},
	author = {Strobl, Thomas},
	month = nov,
	year = {2000},
	note = {arXiv:hep-th/0011240},
}

@article{verlinde_conformal_1990,
	title = {Conformal field theory, two-dimensional quantum gravity and quantization of {Teichmüller} space},
	volume = {337},
	issn = {0550-3213},
	url = {https://www.sciencedirect.com/science/article/pii/055032139090510K},
	doi = {10.1016/0550-3213(90)90510-K},
	number = {3},
	urldate = {2026-12-17},
	journal = {Nuclear Physics B},
	author = {Verlinde, Herman},
	month = jun,
	year = {1990},
	pages = {652--680},
}

@article{kummer_exact_1997,
	title = {Exact path integral quantization of generic {2D} dilaton gravity},
	volume = {493},
	issn = {0550-3213},
	url = {https://www.sciencedirect.com/science/article/pii/S0550321397001430},
	doi = {10.1016/S0550-3213(97)00143-0},
	number = {1},
	urldate = {2026-12-17},
	journal = {Nuclear Physics B},
	author = {Kummer, W. and Liebl, H. and Vassilevich, D. V.},
	month = may,
	year = {1997},
	pages = {491--502},
}

@article{alekseev_path_1989,
	title = {Path integral quantization of the coadjoint orbits of the virasoro group and 2-d gravity},
	volume = {323},
	issn = {0550-3213},
	url = {https://www.sciencedirect.com/science/article/pii/0550321389901302},
	doi = {10.1016/0550-3213(89)90130-2},
	number = {3},
	urldate = {2026-12-17},
	journal = {Nuclear Physics B},
	author = {Alekseev, A. and Shatashvili, S.},
	month = sep,
	year = {1989},
	pages = {719--733},
}

@article{banks_two-dimensional_1991,
	title = {Two-dimensional quantum gravity in {Minkowski} space},
	volume = {362},
	issn = {0550-3213},
	url = {https://www.sciencedirect.com/science/article/pii/055032139190547B},
	doi = {10.1016/0550-3213(91)90547-B},
	number = {3},
	urldate = {2026-12-17},
	journal = {Nuclear Physics B},
	author = {Banks, T. and O'Loughlin, M.},
	month = sep,
	year = {1991},
	pages = {649--664},
}

@article{louis-martinez_exact_1994,
	title = {Exact {Dirac} quantization of all {2D} dilaton gravity theories},
	volume = {321},
	issn = {0370-2693},
	url = {https://www.sciencedirect.com/science/article/pii/0370269394904634},
	doi = {10.1016/0370-2693(94)90463-4},
	number = {3},
	urldate = {2026-12-17},
	journal = {Physics Letters B},
	author = {Louis-Martinez, D. and Gegenberg, J. and Kunstatter, G.},
	month = jan,
	year = {1994},
	pages = {193--198},
}

\end{document}